\documentclass[11pt,a4paper]{article}

\usepackage[utf8]{inputenc}
\usepackage[T1]{fontenc}
\usepackage[margin=2.5cm]{geometry}
\usepackage{graphicx}
\usepackage{amsmath}
\usepackage{array}
\usepackage{authblk}
\usepackage[round,authoryear]{natbib}
\usepackage[hidelinks]{hyperref}
\usepackage[font=small]{caption}

\usepackage{fancyhdr}
\fancypagestyle{plain}{%
  \fancyhf{}%
  \fancyhead[C]{\footnotesize Accepted for publication in \textit{Earth, Planets and Space}.
    DOI: \href{https://doi.org/10.1186/s40623-026-02574-w}{10.1186/s40623-026-02574-w}}%
  \fancyfoot[C]{\thepage}%
}

\title{Magnetospheric electric field effects on ion precipitation at Mercury: BepiColombo/MIPA observations}

\author[1,2,*]{Jonas Rabia}
\author[1]{Hayley N. Williamson}
\author[1]{Yoshifumi Futaana}
\author[1]{Stas Barabash}
\author[3]{Mathias Rojo}
\author[1]{Martin Wieser}
\author[1]{Hans Nilsson}
\author[1]{Manabu Shimoyama}
\author[4]{Anna Milillo}
\author[4]{Alessandro Aronica}
\author[4]{Stefano Orsini}
\author[4]{Valeria Mangano}
\author[4]{Adrian Kazakov}
\affil[1]{Swedish Institute of Space Physics, Kiruna, Sweden}
\affil[2]{Umeå University, Umeå, Sweden}
\affil[3]{Institut de Recherche en Astrophysique et Planétologie, Toulouse, France}
\affil[4]{INAF/Istituto di Astrofisica e Planetologia Spaziale, Rome, Italy}
\affil[*]{Corresponding author: \href{mailto:jonas.rabia@irf.se}{jonas.rabia@irf.se}}

\date{}

\begin{document}

\maketitle

\begin{abstract}
The precipitation of charged particles onto Mercury's surface is a key process in the Hermean system, as it is one of the main loss mechanisms of magnetospheric particles and also results in surface sputtering, an important source of the Hermean magnetospheric ions. These two processes are strongly dependent on the properties of the precipitating particles, in particular their energy, which influences not only how they interact with the surface but also where precipitation occurs. In this study, we use single-particle tracing numerical simulations to study the effect of the global magnetospheric electric field on precipitating particle properties. Ion measurements made by BepiColombo during its second Mercury flyby are used as inputs for our model. Using measured ion distributions, we show that the inclusion of an electric field in the simulations generates a dawn-dusk asymmetry in both the energies of the precipitated ions and the precipitating flux. Furthermore, we demonstrate that the $\vec{E} \times \vec{B}$ drift can induce significant dayside precipitation, which occurs only sporadically in the absence of an electric field.

\end{abstract}

\section{Introduction}

The interaction between the solar wind and Mercury's weak intrinsic dipole magnetic field gives rise to a compact and highly-dynamic magnetosphere. Solar wind charged particles penetrate inside the magnetosphere through the cusp regions,  magnetic reconnections occurring at the dayside, or via Kelvin-Helmholtz instabilities developing along the flanks of the magnetosphere \citep{sundberg_kelvinhelmholtz_2010}. Given Mercury's lack of an ionosphere, solar wind protons thus constitute the dominant plasma population in Mercury's magnetosphere, with densities reaching 1-10 cm$^{-3}$ in the equatorial plasma sheet with observed temperatures ranging from a few hundred to a few thousands of eV \citep{raines_messenger_2011}. \medskip

The bulk magnetospheric plasma is convected around the planet through rapid Dungey cycle circulation \citep{dungey_interplanetary_1961}, occurring on timescales of a few minutes, driven by efficient magnetic reconnection at both the dayside and in the magnetotail. A significant fraction of these particles eventually impact Mercury's surface, releasing implanted solar wind and heavy planetary ions (mainly Na$^{+}$, O$^{+}$, and He$^{+}$) from the regolith. Neutral particles released via sputtering contribute to the formation of a tenuous exosphere. The exospheric atoms and molecules can be eventually ionized and incorporated into the magnetospheric plasma \citep{milillo_surface-exosphere-magnetosphere_2005}. The planetary ions can again precipitate, resulting in sputtering. As a result, Mercury hosts a globally coupled system in which the magnetosphere, exosphere, and surface are linked through exchanges of mass and energy.\medskip

In this context, understanding the motion of charged particles in Mercury's magnetosphere is crucial for determining the properties of the precipitating particles, including their energy and region of precipitation, and thus for gaining insight into the production of newly generated neutral and ionized material. Surface precipitation has been previously studied using hybrid and/or kinetic models \citep[\textit{e.g.,}][]{fatemi_hybrid_2020,lavorenti_solar-wind_2023,lavorenti_maps_2023,cazzola_hybrid_2025}, which self-consistently describe the plasma behavior at global scales, to quantify the influence of solar wind properties and/or interplanetary magnetic field (IMF) orientation on surface precipitation. These models predict larger surface precipitation in the magnetospheric cusps and on the night side as well as an influence of the IMF orientation on the plasma precipitation \citep{lavorenti_maps_2023,fatemi_hybrid_2020}.\medskip

Single-particle trajectory simulations provide a well-suited complementary approach to study the dynamics of individual ions and to quantify the effect of electromagnetic fields. This method consists of tracing the motion of a charged particle embedded in electric and magnetic fields representative of Mercury's magnetospheric configurations. Single-particle tracing allows for disentangling the respective influences of magnetic field-driven gradient and curvature drifts and electric field–driven drifts by omitting the response of the fields to the ion motion, \textit{e.g.,} self-consistent modifications of the electric and magnetic field configuration due to the charged particle motion. This approach allows for the use of charged particle properties measured by spacecraft as input parameters for the simulations. Ion tracing also provides direct access to key quantities such as energy gain, pitch angle, and drift paths. This approach has been applied to Mercury in several studies \citep[\textit{e.g.,}][]{mura_dayside_2005,delcourt_quantitative_2003,delcourt_ion_2010,delcourt_effect_2011,delcourt_response_2024} to investigate the particle dynamics under specific electromagnetic configurations, leading for example to energization \citep{delcourt_ion_2010,delcourt_response_2024} or hemispheric asymmetries in drift motion \citep{delcourt_effect_2011}. In this study, we use single-particle trajectory tracing to specifically investigate the effect of an electric field on the ion surface precipitation using observed ion distributions. \medskip

We use ion measurements made by the Miniature Ion Precipitation Analyzer (MIPA) instrument, part of the Search for Exospheric Refilling and Emitted Natural Abundances (SERENA) instrument suite \citep{orsini_serena_2021} onboard the BepiColombo Mercury Planetary Orbiter (MPO) spacecraft, as inputs for this study. Prior to orbit insertion in November 2026, BepiColombo has made six flybys of Mercury, five of which allowed for MIPA observations. For this work, we select observations from the second Mercury flyby (MFB2) as inputs. MFB2 is of particular interest for several reasons. First, the spacecraft trajectory, from the dusk tail to dawn terminator near the equator, sampled multiple magnetospheric regions in a short time period, giving an almost instantaneous snapshot of the magnetosphere. Second, MFB2 was characterized by the presence of high-energy ions observed close to the planet, both within and outside the loss cone \citep{williamson_bepicolombo_2026}, \textit{i.e.} the range of pitch angles for which particles precipitate onto the surface, as their magnetic mirror point lies at or below the planetary surface. The detection of ions outside the loss cone suggests the presence of a quasi-trapped population, while ions inside the loss cone precipitate directly. These observations are consistent with an active magnetospheric state, \textit{i.e.,} enhanced magnetic reconnection \citep{zhong_messenger_2023}, flux transfer events \citep{imber_messenger_2014, sun_flux_2020}, and substorm-like activity \citep{imber_messenger_2017}, all of which are capable of energizing ions. Finally, the near-equatorial trajectory of MFB2 allows for exploration of equatorial ion dynamics, where magnetic drift, dawn-dusk convective electric field drift, and bounce motion play important roles. Therefore, MFB2 observations are well-suited for investigating the fate of energetic ions on the nightside of Mercury.

This article is organized as follows. In Section~\ref{sec:model}, we describe the single-particle tracing model used in this study, as well as the magnetic field model, electric field model, and ion properties used as inputs. Section~\ref{sec:results} presents the results. Finally, a discussion and a summary of the conclusions of this study are provided in Section~\ref{sec:discussion}.

\section{Model description and inputs}
\label{sec:model}

\subsection{Particle tracing}
\label{sec:tracing}

The global motion of a charged particle in a planetary magnetosphere is governed by the Lorentz force and can be described, neglecting the gravitational force and relativistic effects, as:
\begin{equation}
    m\frac{d\vec{v}}{dt}=q\vec{E} + q(\vec{v} \times \vec{B}) \label{eq_motion}
\end{equation}
with $m$ and $q$ the charge and mass of the particle, $\vec{v}$ its velocity vector, and $\vec{E}, \vec{B}$ the electric and magnetic field vectors, respectively. The particle trajectory is obtained by numerically solving the differential equation (\ref{eq_motion}) using an in-house Python implementation of the Runge-Kutta-Fehlberg (RKF45, \citealt{fehlberg_low-order_1969}) method in this study. This approach simultaneously computes both the 4$^{th}$ and 5$^{th}$-order solutions to the equation of motion and estimates the truncation error to dynamically adjust the integration time step. The typical integration time step varies between 10$^{-4}$ and 10$^{-2}$ seconds depending on the particle velocity and, therefore, its energy.\medskip

The magnetic and electric field models used in this study are described in Sections~\ref{sec:bfield} and \ref{sec:efield}, respectively. In order to reduce the numerical computation time, we use pre-calculated three-dimensional grids covering a range between -3 $R_{M}$ and 3 $R_{M}$ (1 $R_{M}$ = Mercury's radius = 2,440 km) around the planet's center of mass. This three-dimensional domain is uniformly divided in 512 cells along each direction, providing a resolution of $\sim$ 0.012 $R_{M}$ $\simeq$ 28.6 km. In addition, trilinear interpolation on the three-dimensional grids is used to compute the electric and magnetic fields at a given point, further improving the resolution.\medskip

The particle trajectories are computed until they reach the physical or numerical boundary, \textit{i.e.,} Mercury's surface, magnetopause, or the edge of the simulation box on the nightside of the magnetosphere (x$_{MSO} <$ -3 R$_{M}$). MSO (Mercury-Solar-Orbital) is a reference frame centered at Mercury's center of mass, in which X points towards the Sun; Z points northward; and Y completes the right-handed system. To determine whether the magnetopause is reached, the radial distance of the particle from the dipole center is calculated as:
\begin{equation}
    r_{MSM} = \sqrt{x_{MSO}^{2} + y_{MSO}^{2} + (z_{MSO}-dz)^{2}}
\end{equation}
and compared to the magnetopause distance obtained from the analytical model of \cite{shue_magnetopause_1998}, which has been applied to Mercury magnetospheric studies \citep{winslow_mercurys_2013}:
\begin{equation}
    r_{MP} = R_{SS} \Bigl( \frac{2}{1+\mathrm{cos}\theta}\Bigr)^{0.5} \text{ with } \theta= \mathrm{tan}^{-1} \Bigl(\frac{\sqrt{y_{MSO}^{2} + (z_{MSO}-dz)^{2}}}{x_{MSO}} \Bigr)
\end{equation}
Here, $r_{MP}$ denotes the distance between the magnetopause and the center of the magnetic dipole, $R_{SS}$ is the subsolar magnetopause distance, and dz = 0.196 $R_{M}$ is the offset of the dipole relative to the center of mass. The \cite{shue_magnetopause_1998} model is assumed to be cylindrically symmetric around the aberrated MSO coordinate system. The value of $R_{SS}$ adopted in this study is discussed in the following section.\medskip

MSM is a reference frame defined similarly to MSO but centered at Mercury's dipole, which is shifted by 0.196 $R_M$ northward ($+z_{MSO}$) relative to the center of mass. A particle that reaches the magnetopause or edge of the simulation on the nightside is then considered to have escaped, while those that reach the surface are precipitating ions.

\subsection{Magnetic field}
\label{sec:bfield}

The KT17 model \citep{korth_dynamic_2017} is used to calculate the magnetic field strength and direction in the simulation domain. This model, derived from magnetic field measurements by the MESSENGER mission \citep{solomon_messenger_2001}, intends to reproduce the magnetic field in Mercury's magnetosphere. To better reflect the change in the magnetic field induced by global compression and expansion of the magnetosphere, KT17 uses two input parameters, Mercury's heliospheric distance (0.31 AU $\le $ $R_{hel}$ $\le$ 0.47 AU) and a parameter to quantify the magnetic activity, the disturbance index ($DI$) from \cite{anderson_magnetic_2013} (0 $<$ $DI$ $<$ 97). We note that, due to numerical performance considerations, the KT17 model is used here rather than the more recent KTH22 model \citep{pump_revised_2024}. \medskip

\begin{figure}[h!]
    \centering
    \includegraphics[width=\linewidth, trim={0.5cm 1.2cm 1cm 2cm}, clip]{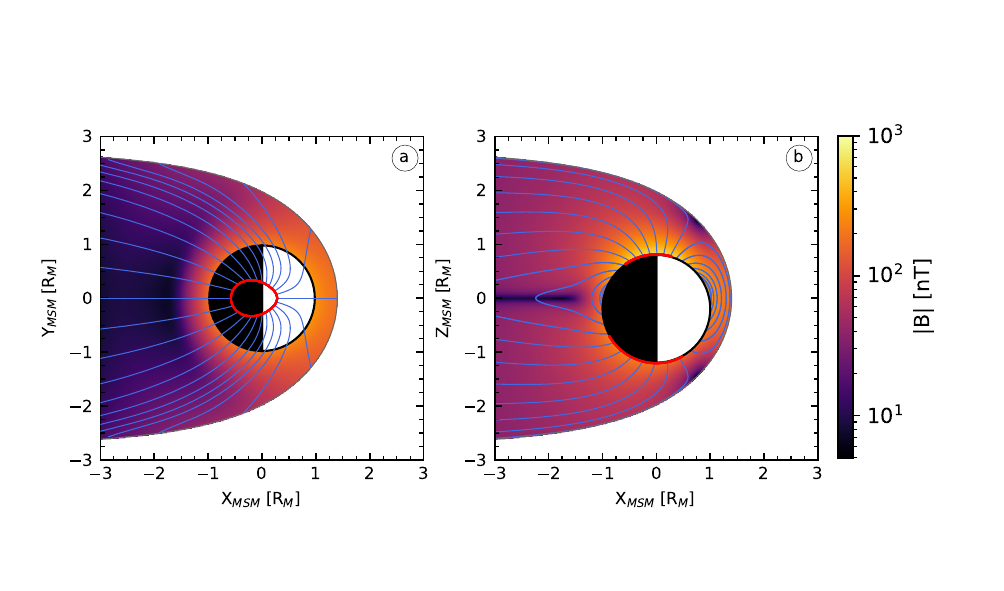}
    \caption{Map of the magnetic field derived from the KT17 model in the MSM coordinates — (a) Magnetic field strength in the magnetic equatorial plane, \textit{i.e.,} at $z_{MSM}$ = 0 $R_{M}$ viewed from the top. (b) Magnetic field strength and field lines in the ($xz$)$_{MSM}$ plane at y = 0 $R_{M}$. The Shue magnetopause derived using $R_{SS}$ = 1.4 $R_{M}$ is displayed as gray lines. Red contours show the open-closed magnetic field lines boundary.}
    \label{fig:magnetic_field_map}
\end{figure}

In this study, Mercury's heliospheric distance is set as $R_{hel}$ = 0.38 AU, \textit{i.e.,} the distance at the closest approach during MFB2. Using an empirical function derived by \cite{korth_dynamic_2017} which links R$_{hel}$, $DI$, and $R_{SS}$, we derived a set of $R_{SS}$ values from 0 $<$ $DI$ $<$ 97. For each $R_{SS}$ value, we calculated the coordinates of the Shue magnetopause and minimized the distance between the modeled magnetopause and the MIPA observation of the outbound magnetopause crossing. The best fit is obtained for DI = 50. Using these parameters, the magnetopause subsolar standoff distance is $R_{SS}$ = 1.4 $R_{M}$ which properly reflects the location of the magnetopause observed by BepiColombo during the outbound trajectory of MFB2. We note that using BepiColombo MEA measurements, \cite{rojo_structure_2024} estimated that the location of the magnetopause crossing is consistent with a disturbance index $DI$ = 0. However, the latter value changes the subsolar distance by only $\sim7 \%$, and uncertainties on the estimate of the magnetopause subsolar distance during MFB2 based on inbound/outbound MEA observations range from 1 – 1.5 $R_{M}$  \citep{rojo_structure_2024}. We therefore choose to retain $DI$ = 50 as a reasonable estimate for MFB2. Figure~\ref{fig:magnetic_field_map} shows the magnetic field strength and topology, obtained for $R_{\mathrm{hel}} = 0.38$ AU and $DI = 50$, that are used throughout this study. In the rest of this study, all calculations relying on magnetic field tracing are performed using the KT17 model with the parameters $R_{hel}$ = 0.38 AU and $DI$ = 50. 

\subsection{Electric field}
\label{sec:efield}

In order to estimate the electric fields responsible for magnetospheric convection, we use a Volland-Stern (VS) model, adapted from the initial description by \cite{volland_model_1978}. This type of model, originally developed to describe the magnetosphere of the Earth, has been routinely adapted and applied in the framework of Mercury over the last years as an idealized representation of the large-scale convection electric field \citep[\textit{e.g.,}][]{delcourt_quantitative_2003,mura_dayside_2005, delcourt_ion_2010,delcourt_effect_2011,harada_deep_2024,delcourt_response_2024}. The model relies on the electric potential $\phi$ on Mercury's surface that is calculated as \citep{delcourt_effect_2011,harada_deep_2024}:
\begin{equation}
    \phi = \begin{cases}
        \phi_{pc} \times \frac{\sin\theta}{\sin\theta_{OCB}} \sin(\lambda_{MSO}-180^{\circ}) & \text{for } \theta < \theta_{OCB} \text{, \textit{i.e.,} in the polar cap} \\
        \phi_{pc} \times \frac{\sin^{4}\theta_{OCB}}{\sin^{4}\theta} \sin(\lambda_{MSO}-180^{\circ}) & \text{for } \theta > \theta_{OCB} \text{,   \textit{i.e.,} in the equatorial region}
    \end{cases}
    \label{eq_polar_cap_potential}
\end{equation}
with $\phi_{pc}$ the polar cap electric potential, $\theta$ the planetocentric colatitude, $\theta_{OCB}$ the colatitude of the open-closed magnetic field line boundary at $\lambda_{MSO}$ as derived from the KT17 model, and $\lambda_{MSO}$ the longitude in the MSO reference frame. \medskip

The boundary between open and closed field lines, and hence the polar cap geometry, are derived from the KT17 magnetic field model to ensure consistency between the magnetic and electric field configurations. In doing so, this approach provides a more physically consistent framework for studying ion transport compared with approaches relying on simplified magnetic geometries or independent electric field configurations. \medskip

\begin{figure}[h!]
    \centering
    \includegraphics[width=0.4\linewidth]{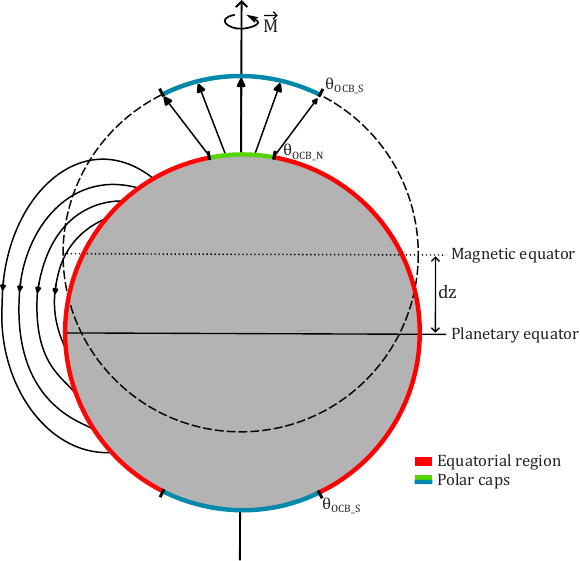}
    \caption{Schematic illustration of the method used to derive the surface potential - Every location within the northern polar cap (green) is mapped onto a virtual sphere shifted by dz, producing an enlarged polar cap as the southern cap (blue). Likewise, every location within the northern equatorial region is magnetically projected onto the southern equatorial region (red). The arrows indicate the direction in which magnetic mapping is performed rather than the actual direction of the magnetic field.}
    \label{fig:schema}
\end{figure}

As we consider a realistic magnetic field configuration, \textit{i.e.,} a dipole shifted northward by dz = 0.196 $R_{M}$ from the center of the planet, the boundaries between the open and closed magnetic field lines are not symmetrical between the two hemispheres, and the polar cap region is larger in the southern hemisphere. As a result, Equation \ref{eq_polar_cap_potential} cannot be applied as is to both hemispheres, as this would create a discontinuity in the surface electric potential at the equator. To address this issue, we instead derive the surface potential of the southern hemisphere from that of the northern hemisphere. In the closed magnetic field line region (\textit{i.e.,}  $\theta > \theta_{OCB}$) each surface potential value in the northern magnetic hemisphere is magnetically projected onto the southern hemisphere to determine the corresponding southern potential. This method ensures that the electric surface potential at the northern and southern footprints of a given magnetic field line is the same, implicitly assuming that magnetic field lines are equipotential. The surface potential in the southern polar cap region is obtained by magnetically projecting the northern polar cap potential (\textit{i.e.,}  $\theta < \theta_{OCB}$) onto a virtual sphere of radius 1 $R_{M}$ shifted by dz = 0.196 $R_{M}$. This produces an enlarged version of the northern polar cap, which is then used to define the southern polar cap. Finally, the surface electric potential is interpolated onto a regular longitude/latitude grid and smoothed using a Gaussian filter with standard deviations $\sigma_{\theta}$ = $\sigma_{\phi}$ = 2.5$^{\circ}$, to remove small discontinuities introduced by the magnetic field mapping. A schematic illustration of the method used to derive the surface potential is presented in Figure \ref{fig:schema}. \medskip

A similar approach was proposed by \cite{harada_deep_2024}, who calculated the Volland–Stern potential on a reference sphere centered on Mercury’s magnetic dipole and also mapped it throughout the magnetosphere assuming equipotentiality along magnetic field lines. However, the OCB geometry used in their formulation is derived from a simplified description of the boundary, where the OCB colatitude obtained at the midnight meridian was used in the Volland–Stern potential distribution. This method therefore does not explicitly retain the full longitudinal and hemispherical asymmetry of the OCB due to Mercury’s offset and asymmetric magnetic field. In the present study, we derive the OCB colatitude at every longitude from the KT17 model, preserving the electric potential distribution necessary for the asymmetric polar cap geometry predicted by the magnetic model. 

\begin{figure}[h!]
    \centering
    \includegraphics[width=\linewidth]{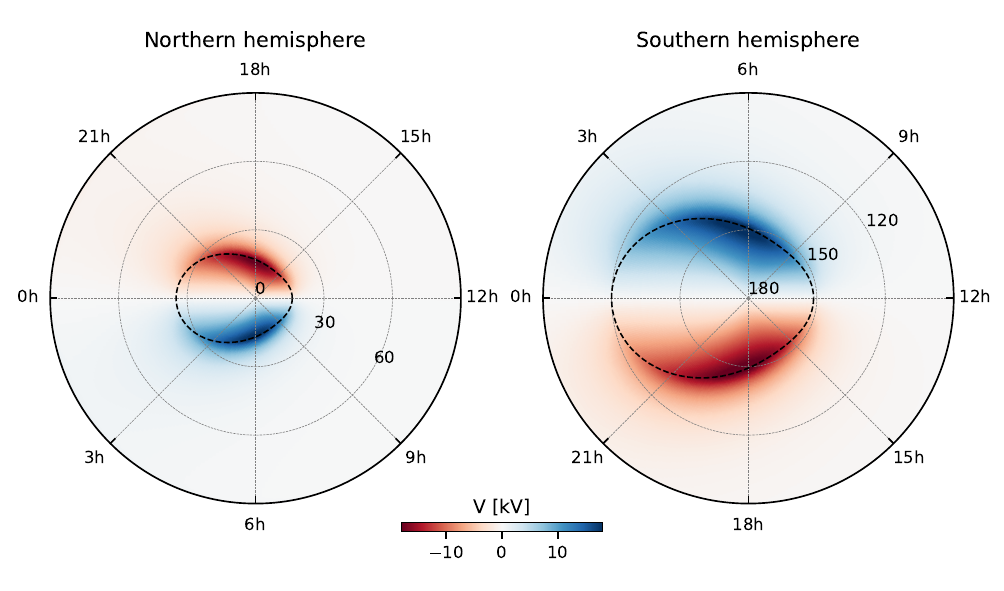}
    \caption{Electric surface potential in kV derived from the Volland-Stern model. The boundaries between open and closed magnetic field lines are displayed as dashed black lines. A polar cap potential $\phi_{pc}$ = 20 kV is used for this calculation.}
    \label{fig:surface_potential}
\end{figure}

\begin{figure}[h!]
    \centering
    \includegraphics[width=\linewidth, trim={0cm 1.2cm 0cm 2cm}, clip]{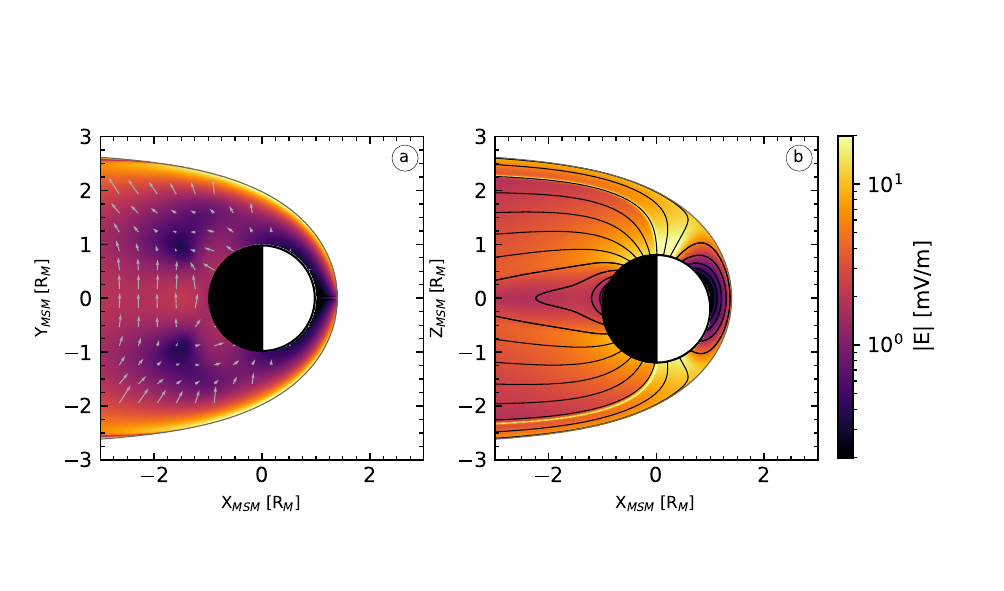}
    \caption{Map of the electric field derived from KT17 and Volland-Stern surface potential models in the equatorial plane (a) and noon-midnight plane (b). The electric field is parallel to the equatorial plane and is oriented in the dawn-dusk direction.}
    \label{fig:electric_field_map}
\end{figure}

For this work, we use a polar cap potential $\phi_{pc}$ = 20 kV, corresponding to a 40-kV cross-polar potential drop. This value is within the range of cross-polar cap potential drop estimated from MESSENGER observations, \textit{i.e.,} 20--$<$60 kV \citep{jasinski_mercurys_2017, sun_messenger_2020, dibraccio_first_2015}. In order to investigate the influence of the electric field on global ion motion, we also conduct simulations with lower and upper bounds to the electric field, \textit{i.e.,} $\phi_{pc}$ = 0 kV and $\phi_{pc}$ = 30 kV, respectively. From the surface electric potential (Figure \ref{fig:surface_potential}), a three-dimensional grid of electric potential is computed by tracing the magnetic field lines from each grid point to Mercury's surface and assigning it the surface potential at the magnetic footprint. This assumes, once again, that magnetic field lines are equipotential, \textit{i.e.,} that the electric field is everywhere perpendicular to the magnetic field ($\vec{E}\cdot\vec{B}=0$). Finally, electric fields are derived from the electric potential using $\vec{E} = -\nabla V$. The results of these calculations are displayed in Figure \ref{fig:electric_field_map}. In the equatorial plane, the electric field exhibits a dominant dawn-dusk component, with a smaller radial component. Within the eclipse region (\textit{i.e.,} -3 $R_{M}$ $\le$ $x_{MSM}$ $\le$ 0 $R_{M}$ and -1 $R_{M}$ $\le$ $y_{MSM}$ $\le$ 1 $R_{M}$) the electric field is directed in the dawn-dusk direction, with a magnitude of 1.4 mV/m for a polar cap potential $\phi_{pc}$ = 20 kV.

\vspace{-0.5cm}
\subsection{Ion properties}
\label{sec:ions}

\begin{figure}[h!]
    \centering
    \includegraphics[width=0.95\linewidth, trim={0cm 1.2cm 0cm 1.9cm}, clip]{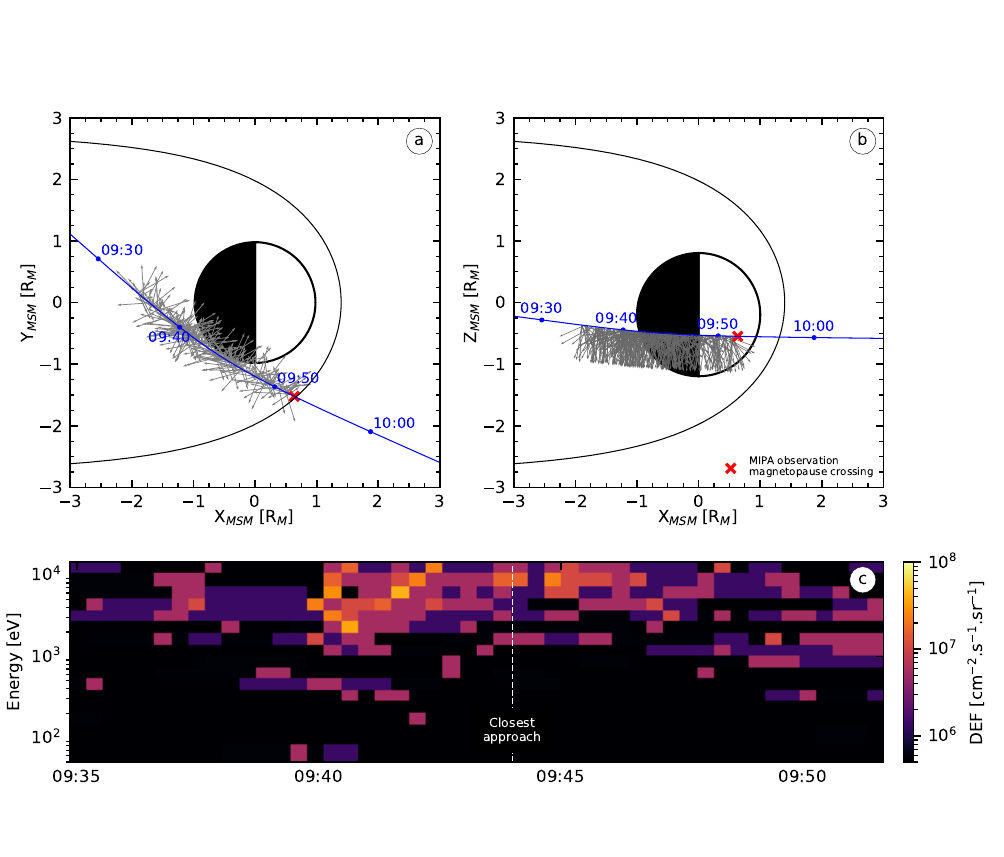}
    \caption{Initial properties of the ions used in the simulation — (a, b) BepiColombo trajectory during MFB2 in Mercury-Solar-Magnetic (MSM) coordinates. Particles are injected along the spacecraft trajectory, with flow directions derived from MIPA observations, represented by the gray arrows. (c) Time-energy-differential energy flux (DEF) spectrogram of the MIPA observations during the time interval considered. The time corresponding to the closest approach (altitude $\sim$ 200 km) is highlighted by a dashed white line.}
    \label{fig:initial_locations}
\end{figure}

The observations made by the MIPA instrument during the Mercury flyby 2 (2022-06-23), as reported by \cite{williamson_bepicolombo_2026}, are used as inputs for this study. During this time period, MIPA was measuring the ions using 16 energy bins, ranging from 30 eV to 14 keV, and 48 look directions or pixels. The total set of look directions covered by MIPA corresponds to a hemispheric field of view of approximately 2$\pi$ steradians. We restrict the observations to the time interval during which MIPA observed significant high-energy ion fluxes ($>$ 1 keV) in the magnetosphere, \textit{i.e.,} between 09:35 and 09:52 (Figure \ref{fig:initial_locations}). \medskip

The particle tracing model requires the initial position and velocity vector of each particle as inputs. These properties are derived using a Monte Carlo approach based on MIPA measurements, which record counts within energy and angular bins defined by the instrument energy and angular resolutions. Each energy/angular bin represents a finite velocity-space volume containing a distribution of particles rather than a single particle with a well-defined velocity vector. The exact energy and direction of the incoming ions within each bin are therefore unknown. Generating a single particle from the center of each bin would artificially neglect the initial velocity distribution and the finite instrumental resolution. Monte-Carlo modeling is therefore used to generate representative ion distributions within each bin. \medskip

For each count recorded by the instrument at a given time $t$, we generate n$_{rand}$ test particles whose initial location is taken as the BepiColombo location at that time. The total number of test particles is therefore determined by the product of $n_{rand}$ $\times$ the total number of MIPA recorded counts within the time interval of interest.

The initial flow directions of the test particles are sampled, in the MIPA reference frame, within the solid angle covered by the pixel that recorded the count. The azimuth of the test particles is chosen as:
\begin{equation}
    \varphi_{\text{min-pix}} \leq \varphi_{rand} \leq \varphi_{\text{max-pix}}
\end{equation}
while the polar angle is sampled as:
\begin{equation}
    \text{sin}(\theta_{\text{min-pix}}) \leq \text{sin}(\theta_{rand}) \leq \text{sin}(\theta_{\text{max-pix}})
\end{equation}
where $\theta$ is defined as the polar angle, or colatitude, measured from the MIPA boresight. The sampling in sin($\theta$) rather than in $\theta$ ensures a proper representation of the solid angle covered by the pixel. The sampled angles correspond to the pixel look directions and are therefore reversed to obtain the incoming particle flow direction. The n$_{rand}$ flow directions are then rotated to the MSO reference frame using SPICE kernels \citep{acton_ancillary_1996}.\medskip

Since MIPA energy bins are logarithmically spaced, the energy of the test particles, denoted $K$ throughout this study to distinguish it from the electric field $\vec{E}$, is randomly selected in logarithmic space within the energy range of the bin that recorded the count, such that:
\begin{equation}
    log(K_{\text{min-bin}}) \leq log(K_{rand}) \leq log(K_{\text{max-bin}})
\end{equation}
The velocity is derived from $K_{rand}$ using an assumed mass of 1 amu (\textit{i.e., } protons, the main population as measured by MIPA) and combined with the measured flow direction to construct the velocity vector. To better reflect the instrument response, the sampling of $\varphi_{rand}$, sin($\theta_{rand}$), and log(K$_{rand}$) is performed using a Gaussian distribution centered on $\mu = \frac{X_{min} + X_{max}}{2}$, with a standard deviation $\sigma$ = $\frac{X_{max} - X_{min}}{4}$, where $X$ refers to either $\varphi$, sin($\theta$), or $K$. This choice favors values near the center of the pixel field-of-view and energy bin while still allowing sampling across the full angular and energy range. We note that performing similar simulations using uniform random distributions within the angular and energy ranges led to similar results. \medskip

The choice of n$_{rand}$ must ensure an appropriate balance between statistical representativeness of the results and computation time. The results presented in the following sections were obtained using n$_{rand}$ = 30, which represent a total of $>$12,000 test particles injected along the BepiColombo trajectory within the simulation box. Figure \ref{fig:initial_locations} shows some of the initial locations and flow directions of the ions injected into our simulation. We note that due to the attitude of the spacecraft and the pointing of the instrument during the flyby, MIPA only sampled particles flowing in the -z direction (Figure \ref{fig:initial_locations}b). \medskip

In order to estimate the surface precipitation flux, the measured counts are converted to differential number flux using the MIPA instrumental response function \citep{williamson_bepicolombo_2026}:
\begin{equation}
    j_{MIPA}(K, \Omega) = \frac{C(K, \Omega)}{\tau \times \eta_{start}\times K_{mid} \times GF(\Omega)}\text{   } [\text{cm}^{-2}.\text{s}^{-1}.\text{sr}^{-1}.\text{eV}^{-1}]
\end{equation}
with $\tau$ the integration time per energy bin, K$_{mid}$ the center bin energy, $\eta_{start}$ the probability a particle is detected by the START detector within MIPA ($\sim$ 18\%), and $GF(\Omega)$  the energy‐independent geometrical factor for each angular pixel (10$^{-7}$–10$^{-6}$ cm$^{2}$.sr.eV/eV). \medskip

Then, each test particle is assigned a fraction of the total flux sampled by the pixel:
\begin{equation}
    \omega = \frac{1}{n_{rand}}\, j_{MIPA}(K, \Omega) \, \Delta K \, \Delta\Omega \text{   } [\text{cm}^{-2}.\text{s}^{-1}]
\end{equation}
with $\Delta K = K_{\text{max-bin}} - K_{\text{min-bin}}$ and $\Delta \Omega = (\varphi_{\text{max-pix}}-\varphi_{\text{min-pix}})\times \big(\text{cos} (\theta_{\text{min-pix}}) - \text{cos} (\theta_{\text{max-pix}})\big)$ the energy and angular coverage of the bins, respectively, and $j_{MIPA}(K,\Omega)$ the differential number flux sampled by MIPA.

To account for changes in particle energy due to the presence of an electric field, Liouville's theorem is applied, which states the phase space distribution function is conserved along the trajectory of the test particles:
\begin{equation}
    f(\vec{r},\vec{p})=\frac{j_{MIPA}(K, \Omega)}{p_{MIPA}^2} = \frac{j_{MIPA}(K, \Omega)}{2m_p K_{MIPA}} = \frac{j_{surf}(K, \Omega)}{2m_p K_{surf}}
    \label{eq_liouville}
\end{equation}
where $f(\vec{r}, \vec{p})$ is the phase-space distribution function defined in momentum space, with units kg$^{-3}$.m$^{-6}$.s$^{3}$,  $\vec{r}$ and $\vec{p}$ correspond to the position and momentum vectors, respectively, and $m_p$ is the proton mass.

This implies that the differential number flux at the surface is modified as:
\begin{equation}
    j_{surf}(K, \Omega) = j_{MIPA}(K, \Omega)\times\bigg(\frac{K_{surf}}{K_{MIPA}}\bigg) \text{   } [\text{cm}^{-2}.\text{s}^{-1}.\text{sr}^{-1}.\text{eV}^{-1}]
\end{equation}

This change in the differential number flux is accounted in the weight of the test particles at the surface as:
\begin{equation}
    \omega_{surf} = \frac{1}{n_{rand}}\, j_{MIPA}(K, \Omega) \bigg(\frac{K_{surf}}{K_{MIPA}}\bigg)\, \Delta K \, \Delta\Omega \text{   } [\text{cm}^{-2}.\text{s}^{-1}]
\end{equation}

Finally, the precipitation flux is derived by adding the test particle weight on the surface $\omega_{surf}$ in $3^{\circ} \times 3^{\circ}$ longitude-latitude sectors. The bin size was chosen to correspond to the maximum gyroradius of a test particle impacting the surface within the considered energy range, while still allowing differentiation between populations with different origins and properties.

\section{Results}
\label{sec:results}

\subsection{Fate of the particles}

\begin{figure}[h!]
    \centering
    \includegraphics[width=\linewidth, trim={0cm 0.5cm 0cm 1cm}, clip]{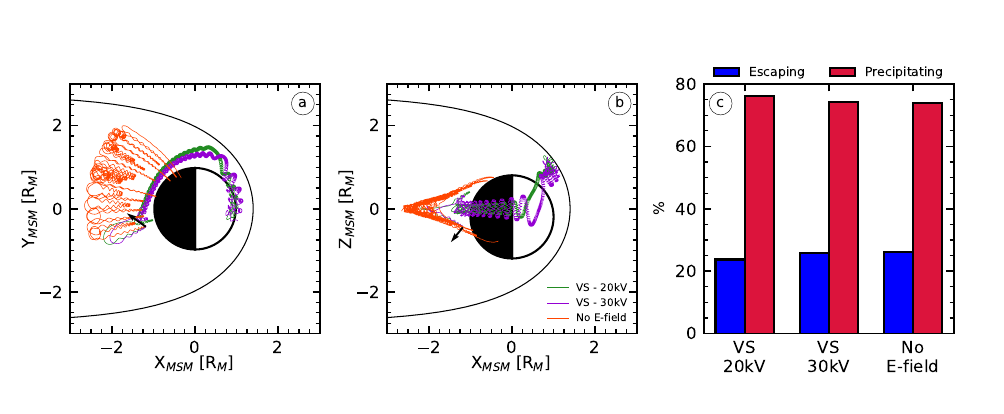}
    \caption{Comparison of single ion trajectories (K = 0.8 keV) in the presence (green and purples lines) and absence (orange lines) of an electric field — (a, b) Trajectories in the MSM reference frame. Panels (a) and (b) display views from the north and dusk directions, respectively. The initial flow direction of the ion is displayed as a black arrow. (c) Histogram of the fate of the ions injected in our simulation. Ratios are calculated with respect to the total number of initially injected test particles.}
    \label{fig:traj_histo}
\end{figure}

Using the models described in Sections~\ref{sec:tracing}--\ref{sec:efield} and the initial ion properties from Section~\ref{sec:ions}, we then forward-trace the trajectory of the ions in Mercury's magnetosphere. Simulations are performed using $\phi_{pc}$ = 0 kV (no electric field), 20 kV (VS — 20 kV), and 30 kV (VS — 30 kV). An example of single particle trajectories, with an initial energy $K$ $\simeq$ 0.8 keV in each of these fields is shown in Figure \ref{fig:traj_histo}(a,b). While 0.8 keV is not representative of the bulk energy of the ion population observed during MFB2 (Figure \ref{fig:initial_locations}), it was chosen as a representative energy based on MESSENGER observations in the central plasma sheet \citep{gershman_ion_2014, raines_messenger_2011}.

When excluding the electric field, the ion undergoes a classical bounce motion while drifting eastward due to gradient and curvature drifts. The precipitation onto the dusk sector occurs after $\sim$ 12 minutes in the simulation. The addition of an electric field significantly modifies the global trajectory of the particle. In addition to the drift motion, the ion is carried by the dawn-dusk electric field (Figure \ref{fig:electric_field_map}a). As a consequence, the ion reaches the terminator in about 100 seconds. On the dayside, the ion displays the characteristic drift shell splitting of a Shabansky orbit \citep{shabansky_processes_1971}, bifurcating toward high-latitude regions where the magnetic field strength is weaker due to the compression of the dipole field. However, it reaches the magnetopause before completing a full orbit. The ion trajectories are relatively similar for both values of cross polar cap potential, \textit{i.e.,} 20 kV and 30 kV. \medskip

Figure \ref{fig:traj_histo}c quantifies the fate of the particles as a function of the electric field model used. Interestingly, even though the overall trajectories of the ions are significantly affected by the electric field, the number of particles precipitating onto the surface of Mercury is relatively similar between the three models, about 75$\%$ of all particles. Importantly, among the particles observed and studied, none are trapped or complete several orbits around the planet before precipitating, regardless of their initial energy. \medskip

\subsection{Influence of the electric field on ion precipitation}
\label{sec:precipitation}

We restrict the study to the particles precipitating onto Mercury's surface and compare the results of the simulations performed with and without electric fields in order to understand the contribution of the ion population measured by MIPA during MFB2 to surface precipitation. We note that this therefore does not represent total ion precipitation due to limited population sampling, but rather the fate of the observed MFB2 high energy populations. For the sake of simplicity, we show only the results obtained with an electric field calculated with $\phi_{pc}$ = 20 kV. For $\phi_{pc}$ = 30 kV, the results are similar. \medskip

\begin{figure}[h!]
    \centering
    \includegraphics[width=\linewidth]{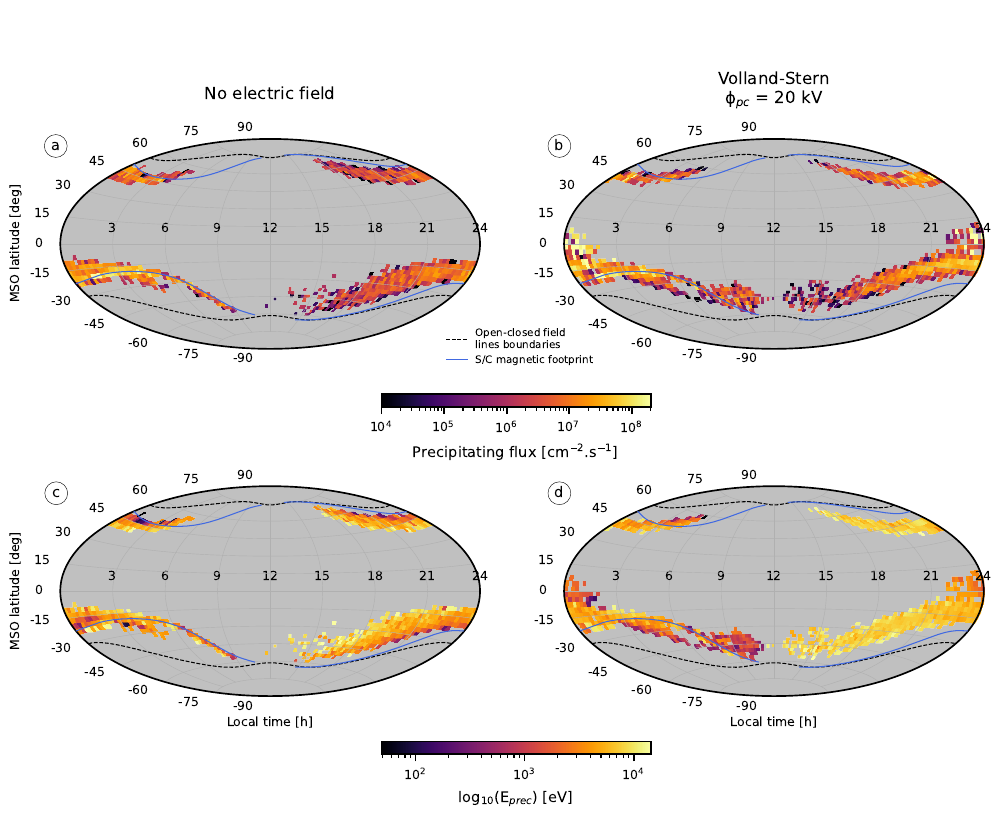}
    \caption{Maps of ion precipitation regions for the no electric field case (a, c) and $\phi_{pc}$=20 kV case (b, d) — (a, b) Ion precipitating flux onto the surface (c, d) Energy of the test particles when reaching the surface. The boundaries between open and closed magnetic field lines are represented as black dotted lines. The magnetic footprint of the BepiColombo spacecraft during MFB2 calculated using KT17 is displayed as solid blue lines.}
    \label{fig:precipitation_maps}
\end{figure}

Figure \ref{fig:precipitation_maps} shows the predicted surface precipitation of the ion population sampled by MIPA during MFB2. Regardless of electric field inclusion, most of the precipitation is located in the southern hemisphere as a consequence of the initial flow directed towards -z (Figure \ref{fig:initial_locations}b). Precipitation occurring in the northern hemisphere reflects the bounce motion of the test particles. \medskip

In the midnight-dawn sector (local time between 0h and 9h), most of the precipitation is distributed along the spacecraft magnetic footprint, suggesting that these consist of ions precipitating directly after being sampled by the instrument. Precipitation also occurs in the dusk-to-post-midnight sector (18h-3h) due to ion drift motion when no electric field is taken into account, and due to the combination of the drift motion and the dawn-dusk electric field in the other case. The main differences occur in the noon sector (9h-15h) and near the midnight equatorial band, in which precipitation only occurs when an electric field is present. In the 12h-24h local time sector, surface precipitation in both hemispheres is shifted by a few degrees equatorward when an electric field is included. This effect results from the $\vec{E}\times\vec{B}$ drift, which in the nightside of the magnetosphere is directed planetward, driving inward transport of charged particles (Figure \ref{fig:electric_field_map}a) and consequently shifting the surface precipitation toward lower latitudes. \newpage

The global dawn-dusk electric field also accelerates ions.  Figure \ref{fig:precipitation_maps}d displays a clear pattern in which the final energy of the particles precipitating in the dusk sector is greater than that of the dawn sector. This energy gain translates into an increase of the precipitation flux associated with the ion population measured during MFB2 (Equation~\ref{eq_liouville}) in both the noon sector and in the midnight equatorial band (Figure \ref{fig:precipitation_maps}b). We emphasize that the higher precipitating flux reported here should not be interpreted as an increase in the total number of precipitating particles but rather as a change in their energy prior to precipitation, leading to a redistribution of particles in velocity/energy space. Using our electric field model, we obtain a precipitating flux associated with the MIPA ion population ranging from 10$^{5}$ to 10$^{8}$ cm$^{-2}$.s$^{-1}$, consistent with results derived from other modeling works \citep[\textit{e.g.,}][]{cazzola_hybrid_2025,lavorenti_solar-wind_2023}.\medskip

\begin{figure}[h!]
    \centering
    \includegraphics[width=0.88\linewidth, trim={0cm 1cm 0cm 2cm}, clip]{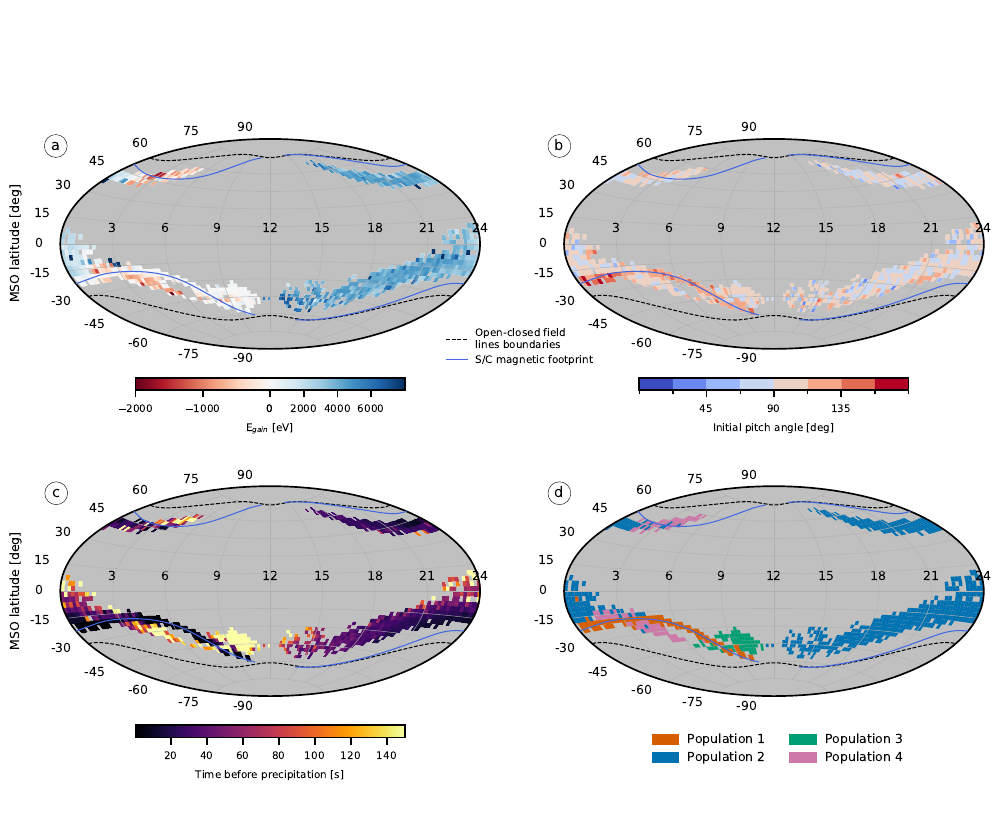}
    \caption{Maps of the precipitating particle properties for the $\phi_{pc} = 20$ kV case — Energy gain defined as $K_{gain} = K_{precipitation} - K_{initial}$ (a), initial pitch angle (b), and time spent in the simulation box before precipitation (c) of the test particles. Panel (d) highlights the four ion populations identified based on the properties shown in panels (a-c).}
    \label{fig:e_gain_maps}
\end{figure}

Figure \ref{fig:e_gain_maps}a quantifies the total energy gain of the test particles in the electric field case, defined as $K_{gain} = K_{precipitation} - K_{initial}$, as well as initial pitch angle (b), and time elapsed between their initial location and precipitation (c). Using a rough approximation, the maximum energy that an ion can gain as it propagates from dawn to dusk in the equatorial electric field is $K_{gain-max} \simeq \vec{E}_{dawn-dusk}\times2 R_{M} \simeq$ 7 keV using $\vec{E}_{dawn-dusk}$ = 1.4 mV/m (Section~\ref{sec:efield}), which is consistent with the upper limit of the energy gain in Figure \ref{fig:e_gain_maps}a. In rare cases ($<$0.5\% of the total test particles), the energy gain reaches 10–20 keV. This corresponds to particles undergoing long-lasting bounce motions while remaining  confined on the dawn side of the magnetosphere due to a partial cancellation between the $\vec{E} \times \vec{B}$ drift and the gradient/curvature drift. Although magnetic field lines are equipotential, the particles do not remain attached to a single field line but slowly drift across neighboring ones. As a result, they continuously sample different magnetic field lines with slightly different electric potentials, allowing for a cumulative energy gain. In addition to this direct acceleration associated with the electric potential difference, inward transport toward regions of stronger magnetic fields driven by the $\vec{E} \times \vec{B}$ drift can also lead to betatron energization. The quantification of this contribution in our numerical simulation shows that, for the population considered here, betatron acceleration remains secondary compared to direct acceleration resulting from electric potential drops.

From the surface precipitation, four different ion populations can be distinguished, with each exhibiting distinct properties in terms of initial pitch angle, energy, precipitation region, and energy gain (Figure \ref{fig:e_gain_maps}d):

\begin{enumerate}
    \item Precipitation along the BepiColombo magnetic footprint (0h-9h) with an initial pitch angle $ \alpha>$120$^\circ$, which is most likely close to or within the loss cone \citep[loss cone size $\sim$ 30-50$^\circ$,][]{williamson_bepicolombo_2026}. As a consequence, they rapidly precipitate without gaining energy.
    \item  Dusk-midnight precipitation (15h-0h-3h), generated by ions with pitch angles close to 90$^\circ$, allowing them to propagate and gain energy for a longer time in the magnetosphere.
    \item[(3), (4)] Dayside (6h-12h) and dawn (2h-6h) precipitation, generated by a quasi-perpendicular ($60^{\circ} < \alpha < 120^{\circ}$) pitch angle population originating from the dawn flank of the magnetosphere. The direction of propagation depends on a competition between curvature, gradient, and $\vec{E} \times \vec{B}$ drifts, which is discussed in the following paragraph.
\end{enumerate}

When considering an electric field, the test particles experience curvature ($\vec{v_{c}} = \frac{mv_{\parallel}^{2}}{qB^{2}}\frac{\vec{B}\times(\vec{B}.\nabla)\vec{B}}{B^{2}} \propto K_\parallel \propto K$), gradient ($\vec{v}_\nabla = \frac{m v_\perp^2}{2 q B} \frac{\vec{B} \times \nabla \vec{B}}{B^{2}}  \propto K_\perp \propto K$), and $\vec{E}\times\vec{B}$ ($\vec{v}_{\vec{E}\times \vec{B}} = \frac{\vec{E}\times \vec{B}}{B^2}$) drifts along their trajectories. In the dawn flank of the magnetosphere, the $\vec{E} \times \vec{B}$ is directed counterclockwise when observed from the northern pole. As a result, low-energy particles, subject to weak gradient and curvature drifts, are forced to propagate towards the dayside. Due to the weak electric field in this region, they barely gain energy. Conversely, protons with higher energies are subject to stronger gradient and curvature drifts clockwise-directed, which compensate for the $\vec{E} \times \vec{B}$ drift. They therefore propagate towards the nightside, opposite to the electric field direction in the dawn sector (Figure \ref{fig:electric_field_map}a), and lose energy \big($\text{sign}(K_{gain}) = \text{sign}( q\vec{E}.\vec{v}) <0$\big). A summary of the four ion populations identified and their properties is provided in Table~\ref{tab:populations} and there precipitation regions are highlighted in Figure \ref{fig:e_gain_maps}d.

\begin{table}[h!]
\centering
\small
\begin{tabular}{>{\centering\arraybackslash}p{1.5cm}|>{\centering\arraybackslash}p{1.5cm}|>{\centering\arraybackslash}p{1.8cm}|>{\centering\arraybackslash}p{2cm}|>{\centering\arraybackslash}p{2cm}|>{\centering\arraybackslash}p{1.6cm}|>{\centering\arraybackslash}p{2.4cm}}
Population number& Initial location& Initial pitch angle  &Initial energy& Precipitation region &Energy gain&Driving physical process\\\hline
(1)&Nightside&$>$120$^{\circ}$ &0.03–14 keV (full input energy range)&0-9h, along BepiColombo footprint&$\sim$ 0 &Loss cone population\\\hline
(2)&Nightside&40$^{\circ}<\alpha<$120$^{\circ}$ &0.03–14 keV (full input energy range)&15-3h, dusk-midnight sectors&2–7 keV&Mirror and duskward drift, energization by dawn-dusk $\vec{E}$ field\\\hline
(3)&Dawn flank&40$^{\circ}<\alpha<$120$^{\circ}$ &$<$ 2 keV&6-12h, dayside&$\sim$ 0&Counterclockwise (dayside) drift induced by the dominant $\vec{E} \times \vec{B}$ drift\\\hline
(4)&Dawn flank&40$^{\circ}<\alpha<$120$^{\circ}$ &$>$ 2 keV&2-6h, dawn-night sector&$<$ 0&Clockwise (nightside) drift induced by the dominant gradient and curvature drifts\\ \hline
\end{tabular}
\caption{Properties of the four precipitating ion populations identified in this study}
\label{tab:populations}
\end{table}

\clearpage

\section{Discussion and conclusions}
\label{sec:discussion}

In this study, we investigated the influence of electric fields on proton trajectories in Mercury's magnetosphere using a test particle approach. BepiColombo/MIPA observations acquired during MFB2 have been used as inputs for the model. \medskip

A key strength of the present study is the use of an electric field model fully consistent with the KT17 magnetic field model. Previous studies at Mercury have sometimes combined KT17 with Earth-like Volland–Stern formulations or simplified polar cap geometries that are not fully self-consistent with Mercury’s magnetospheric topology, potentially affecting the resulting particle dynamics. By constructing both the polar cap configuration and the electric potential directly from the KT17 model, the present approach provides a more physically consistent description of ion transport in Mercury’s magnetosphere. \medskip

We showed that the inclusion of an electric field modifies the trajectories of the ions (Figure \ref{fig:traj_histo}ab), while the total fraction of precipitating particles remains largely unchanged (Figure \ref{fig:traj_histo}c). The weak sensitivity of the precipitation rate to the electric field suggests that precipitation is mainly governed by the limited spatial extent of Mercury's magnetosphere. Surface precipitation is thus the dominant loss process for the near-Mercury equatorial ion population sampled by MIPA in MFB2, compared to magnetopause escape and tail loss. In this context, the global dawn-dusk electric field only accelerates the plasma convection around the planet, resulting in faster surface precipitation across a wider range of energies but only weakly affecting the total precipitation flux. This is an important result, as it implies that the occurrence of ion precipitation is much less sensitive to the large-scale electric field, whose strength and structure remain poorly constrained. However, the energization of precipitating particles due to the electric field can modify sputtering and backscattering yields and should therefore be considered in plasma-surface interaction models.\medskip

In Section~\ref{sec:precipitation}, we demonstrated that the presence of an electric field allows for increased dayside ion precipitation, energization of the precipitating particles, and thus increase of the precipitating flux as a consequence of Liouville's theorem. The simulations show that the low-energy ions observed on the dawn flank of the magnetosphere are transported towards the dayside by the $\vec{E} \times \vec{B}$ drift and precipitate. The $\vec{E} \times \vec{B}$ drift, directed planetward on the nightside of the magnetosphere, also drives inward transport of charged particles. As a result, the surface precipitation is shifted toward low-latitude regions when an electric field is considered. This mechanism can produce low-latitude precipitation through magnetospheric circulation alone, without requiring specific conditions identified in hybrid simulations, such as an equatorward shift of the open-closed field line boundary under southward IMF conditions or an increase of the solar wind dynamic pressure \citep{fatemi_hybrid_2020, lavorenti_maps_2023}. This change in precipitation patterns likely arises from the different magnetic and electric field configurations considered, as well as the different particle populations investigated. Additionally, hybrid simulations describe the response of a global plasma population to external conditions, whereas our simulations trace a specific ion population measured by MIPA during MFB2 with fixed initial conditions in terms of position, energy, and pitch angle. \medskip

To examine the possibility of sampling bias, we estimated the surface coverage, using the same Monte Carlo approach, assuming the total phase space coverage allowed by the MIPA instrument design, including angular pixels and energy bins with no counts. To do so, we traced test particles from every angular pixel (\textit{i.e.,} 48 look directions) and energy bins  (\textit{i.e.,} 16 bins) over the time interval considered. The results of these simulations, displayed in Figure S1, indicate that the surface coverage obtained from the complete MIPA field-of-view is comparable to that derived from the pixels and energy bins in which ions were actually detected. This demonstrates that, during MFB2, the ion measurements obtained by MIPA provide a statistically representative sampling of the precipitating ion population within the portion of velocity space accessible to the instrument along the BepiColombo trajectory.\medskip

Finally, we find that the value of the polar cap potential ($\phi_{pc}$ = 20 kV or 30 kV) does not have a strong effect on the trapping of the ion population measured by MIPA, \textit{i.e.,} protons completing multiple Shabansky orbits around the planet. To further assess the role of the electric field, we performed an additional simulation with $\phi_{pc}$ = 0 kV. Even in the absence of an electric field, using $>12000$ particles distributed along the BepiColombo trajectory, less than ten protons complete a full Shabansky orbit. These protons then eventually precipitate at the beginning of the second orbit and therefore cannot be considered as a trapped population. These observations suggest that MIPA could not have measured a trapped population during BepiColombo MFB2 and that, if such a population exists, it requires specific properties in terms of initial location, energy, and pitch angle in order to form.\medskip

The charged particles traced in this work will eventually interact with Mercury's surface, where they can either backscatter or sputter particles from the regolith, producing Energetic Neutral Atom (ENA) ($K >$ 10 eV). These ENAs can subsequently be monitored by an ENA instrument onboard BepiColombo Mercury Magnetospheric Orbiter (Mio) \citep{saito_scientific_2010, orsini_serena_2021}. Observations of such ENA emissions could, therefore, be used as an indirect diagnostic of the electric field, providing information on its properties, \textit{e.g.,} strength and orientation. This study illustrates that combining ion and ENA measurements from BepiColombo with particle tracing simulations offers a powerful approach to better understand the plasma circulation in Mercury's magnetosphere.

\newpage

\section*{List of abbreviations}

\begin{tabular}{lp{12cm}}
DI & Disturbance Index\\
ENA & Energetic Neutral Atoms \\
IMF & Interplanetary Magnetic Field \\
MEA & Mercury Electron Analyzer \\
MESSENGER & MErcury Surface, Space ENvironment, GEochemistry, and Ranging spacecraft\\
MFB & Mercury FlyBy \\
MIPA & Miniature Ion Precipitation Analyzer \\
MPO & Mercury Planetary Orbiter \\
MSM & Mercury-Sun-Magnetospheric coordinate system\\
MSO & Mercury-Solar-Orbital coordinate system\\
SERENA & Search for Exospheric Refilling and Emitted Natural Abundances \\
VS & Volland-Stern model\\
\end{tabular}

\section*{Declarations}

\subsection*{Availability of data and materials}

Data generated and used in this study will be released publicly upon completion of the review process to ensure consistency with the final, peer-reviewed version of the manuscript.

\subsection*{Competing interests}
The authors declare no competing interests.

\subsection*{Funding}

J.R is funded by Vetenskapsrådet grant 2024-04699. Other Swedish Institute of Space Physics authors are supported by Swedish National Space Agency grant 2018-00067 for long-term support of the MIPA sensor. SERENA is supported by the Italian Space Agency (ASI) and by the Italian National Institute of Astrophysics (INAF) under SERENA agreement no. 024-66-HH.0 “Attività scientifiche per il Payload SERENA su Bepi-Colombo, relative alla fine della fase di crociera e fase operativa”.

\subsection*{Authors' contributions}

JR was responsible for the methodology development, implementation of the model, formal analysis, validation, and visualization of the results. HNW is responsible for MIPA data curation, and contributed to the conceptualization of the study, funding acquisition, and validation of the results. YF implemented the single-particle tracing model, and contributed to the conceptualization of the study, and validation of the results. SB served as PI of MIPA and was responsible for project administration, funding acquisition, conceptualization of the study, and validation of the results. MR contributed to the development and validation of the electric field model. MW, HN, and MS contributed to the conceptualization of the study and validation of the results. AN, AA, SO, and VM are responsible for project administration within the SERENA instrumental package. AK contributed to SERENA data distribution. All co-authors contributed to the writing and discussion of the paper.

\subsection*{Acknowledgments}

French co-authors acknowledge the support of Centre National d’Etudes Spatiales (CNES, France) to the BepiColombo mission.

\bibliographystyle{apalike}
\bibliography{references}

\end{document}